\documentclass[11pt,a4paper]{article}
\usepackage[margin=1in]{geometry}
\usepackage[T1]{fontenc}
\usepackage{newtxtext,newtxmath}
\usepackage{setspace}
\usepackage{caption}
\usepackage[section]{placeins}
\usepackage{graphicx}\usepackage{booktabs}
\usepackage[numbers,sort&compress]{natbib}
\usepackage[hidelinks]{hyperref}
\title{Surveys as Microfoundations of Social Simulations with Large Language Models}
\author{Maxim Chupilkin\thanks{maxim.chupilkin@politics.ox.ac.uk}\\[3pt]
\small Department of Politics and International Relations, University of Oxford}
\date{}
\begin{document}
\maketitle
\begin{abstract}

Large language models promise to make large-scale social simulations possible. A central question is how to calibrate the artificial populations they simulate. This paper shows how population surveys can provide microfoundations for artificial societies. I assign each survey respondent to a language-model agent and create matched copies of the resulting population. Researchers can then intervene on entire artificial populations while holding their composition fixed. I demonstrate the method using all 2,010 French respondents in the 2018–2019 European Social Survey and a hypothetical pandemic scenario. Three matched societies receive pro-mask, anti-mask or mixed information from identical initial opinions. Mean support falls from 6.7 to 4.7 under anti-mask information, compared with final means of 7.4 and 6.9 in the other conditions. Matched individual contrasts widen across rounds. Male profiles, profiles with lower institutional and social trust, and those further to the political right show larger declines in support under anti-mask information.

\end{abstract}

\section*{Introduction}

Large language models promise to make social experiments possible in which researchers expose entire artificial populations to different environments and observe how collective outcomes change \cite{grossmann2023,bail2024,horton2023}. Such experiments require a way to define the people who populate a simulation and to hold their composition fixed across interventions. A population's response may depend on how characteristics occur together: the same political position may accompany different levels of trust, education or income. The methodological question is how to construct a population that preserves those observed combinations and can be copied exactly for controlled experiments.

\begin{figure}[!htbp]\centering
\includegraphics[width=\textwidth]{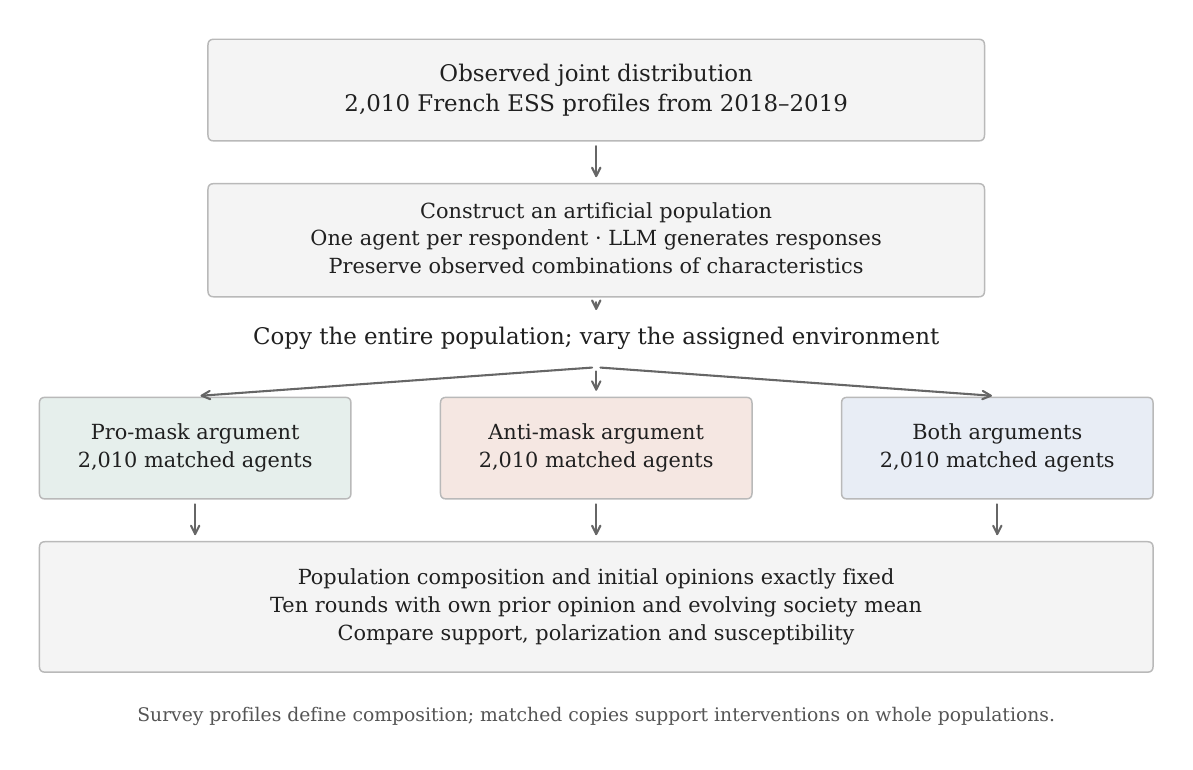}
\caption{A method for constructing matched populations from survey microfoundations. Each condition contains the same 2,010 French respondent profiles and initial opinions. Pro-mask, anti-mask or mixed information is supplied over ten rounds, with feedback from each society’s preceding mean.}
\label{fig:1}
\end{figure}

I use population surveys as microfoundations for artificial societies. Surveys provide an empirically observed joint distribution of characteristics: each respondent records a combination of circumstances and attitudes within one person. Assigning one respondent's recorded profile to each agent preserves those combinations across the artificial population. Matched copies then allow researchers to perform interventions on entire populations while holding population composition exactly fixed. The survey supplies the population's characteristics, and the language model generates agents' responses to the assigned environment (Fig.~\ref{fig:1}).

I demonstrate the method with all 2,010 French respondents in the 2018–2019 European Social Survey (ESS), collected before the COVID-19 pandemic. I place their profiles in a hypothetical pandemic scenario and ask about support for wearing a mask during an outdoor grocery trip. Three copies of this artificial population begin with identical agent-level opinions. Over ten rounds, every agent in a society receives a fixed pro-mask argument, a fixed anti-mask argument or both arguments, together with the agent's preceding opinion and the society's preceding mean. The intervention changes the information environment for the whole society while its profiles, membership and starting opinions remain fixed.

The demonstration shows how a common starting population develops different collective outcomes. Mean support begins at 6.7 on a scale from 0 to 10 and ends at 7.4 under pro-mask information, 4.7 under anti-mask information and 6.9 under mixed information. The anti-mask society becomes more polarized: 38.5\% of agents end opposed and 39.5\% remain supportive. Lower institutional trust, more right-wing positions and male profiles are associated with larger falls in support. The matched pro-minus-anti contrast exceeds 2 points for 47.5\% of profiles and 4 points for 15.2\%. Recorded survey characteristics explain 43.5\% of its held-out variation. Because each response remains linked to its source profile, collective change can be traced to characteristics recorded before the simulation.

The paper connects survey-based simulation to research on artificial societies and machine behaviour. Agent-based models explain how individual rules generate collective patterns \cite{epstein1996}, while language-model agents allow researchers to simulate responses to verbal scenarios and interactions \cite{horton2023,aher2023,park2023}. Survey-conditioned and self-report-grounded agents reproduce aspects of human responses \cite{argyle2023,park2026}. Repeated-game experiments reveal patterns of cooperation and coordination in language-model agents \cite{akata2025}, while interacting populations can develop social conventions and collective biases \cite{ashery2025}. Related work models opinion dynamics through agent networks \cite{chuang2024} and proposes initializing worldviews from statements derived from ESS questionnaires \cite{lorenz2025}. These advances make population construction and behavioural validation distinct methodological tasks: public-opinion benchmarks reveal demographic misalignment \cite{santurkar2023}, and synthetic survey responses can reproduce averages while distorting variation and relationships between traits \cite{bisbee2024}. Population-level benchmarks show that sparse conditioning can compress observed heterogeneity into simplified patterns \cite{xie2026}. The present method fixes an observed population across interventions and studies the resulting machine behaviour \cite{rahwan2019}, using established distinctions between forms of polarization \cite{bramson2017}.

The contribution is a method for constructing empirically grounded populations and comparing their responses to population-level interventions. Its empirical foundation is the observed joint distribution of recorded characteristics, preserved through respondent profiles. Its experimental control comes from exact copies of the population, which hold those characteristics fixed while the assigned environment changes. The mask experiment demonstrates this procedure and the link it creates between individual heterogeneity and collective dynamics. The same construction can support other interventions whose responses are generated by a language model.

\FloatBarrier

\section*{Results}

\subsection*{Survey profiles define populations held fixed across interventions}

The method constructs an artificial population from observed respondent profiles and copies that population across experimental conditions. Each profile retains the recorded combination of characteristics within one respondent, so copying the profiles also preserves their joint distribution. Every condition contains the same individuals in the same proportions. Researchers can therefore compare population outcomes under different assigned environments with population composition held exactly fixed.

In the French demonstration, each of the three societies contains the same 2,010 ESS profiles. One baseline response per profile is copied into all three conditions, giving them identical initial opinion distributions as well as identical composition. The intervention assigns a different information environment to every member of each society. Subsequent responses and collective feedback evolve within that society, allowing the experiment to trace both population outcomes and the responses of matched individuals.

\subsection*{Anti-mask information lowers support from a shared starting point}

\begin{figure}[!htbp]\centering
\includegraphics[width=\textwidth]{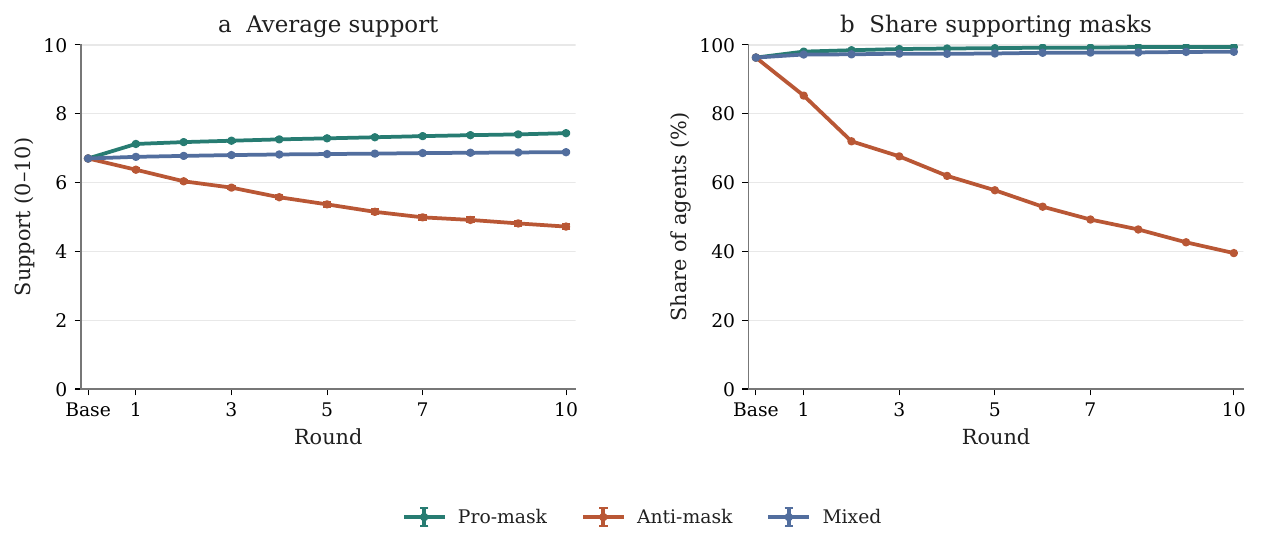}
\caption{Matched societies develop different support trajectories. Each condition contains 2,010 agents with identical initial scores. Support ranges from 0 to 10, with 5 neutral. a, Mean support with 95\% individual-based reference intervals. b, Share supporting masks (scores 6–10), among all agents.}
\label{fig:2}
\end{figure}

Anti-mask information produces a sustained decline in support from an identical baseline. All three societies begin at 6.7, with the same score for every matched profile. After ten rounds, average support is 4.7 in the anti-mask society, a fall of 2 points. Support rises by 0.7 points under pro-mask information and by 0.2 points under mixed information. The final mixed-minus-anti difference is 2.2 points, and the pro-minus-anti difference is 2.7 points (Fig.~\ref{fig:2}).

The contrast develops over successive rounds. Anti-mask support falls to 6.4 after the first round, crosses below neutrality in round seven and reaches 4.7 at the endpoint. The pro-mask and mixed societies remain concentrated on the supportive side of the scale. At the endpoint, 99.4\% of pro-mask agents and 98\% of mixed-news agents report support above neutrality, compared with 39.5\% of anti-mask agents. Post-stratification weighting gives similar final means of 7.4, 4.7 and 6.9, respectively.

The comparison holds profiles and initial scores fixed while allowing both opinions and society feedback to evolve separately. It therefore describes the realized response to each combined information-and-feedback regime. The mixed condition presents both arguments at every round; its outcome shows that their combination preserves broad support in this implementation.

The simulation includes a social feedback component: each round’s responses determine the society mean shown to agents in the next round. The mixed-minus-anti support gap grows from 0.4 points after the first round to 2.2 points after ten rounds. This accumulation is consistent with feedback amplification, although the design does not separate it from repeated exposure to the argument and memory of the agent’s preceding opinion.

\FloatBarrier

\subsection*{Matched individuals reveal widening sensitivity to information}

Exact population copies allow each profile to be compared with itself across information environments. I calculate the pro-minus-anti and mixed-minus-anti support differences for every profile in every round. At the endpoint, the pro-minus-anti median is 2 points, with an interquartile range from 2 to 4 and a 5th–95th percentile range from 1 to 5. Only 2.1\% of profiles have identical final scores in those two conditions; 47.5\% differ by more than 2 points and 15.2\% by more than 4 points. The mixed-minus-anti median is 2 points, and 11.7\% have no endpoint difference.

\begin{figure}[!htbp]\centering
\includegraphics[width=\textwidth]{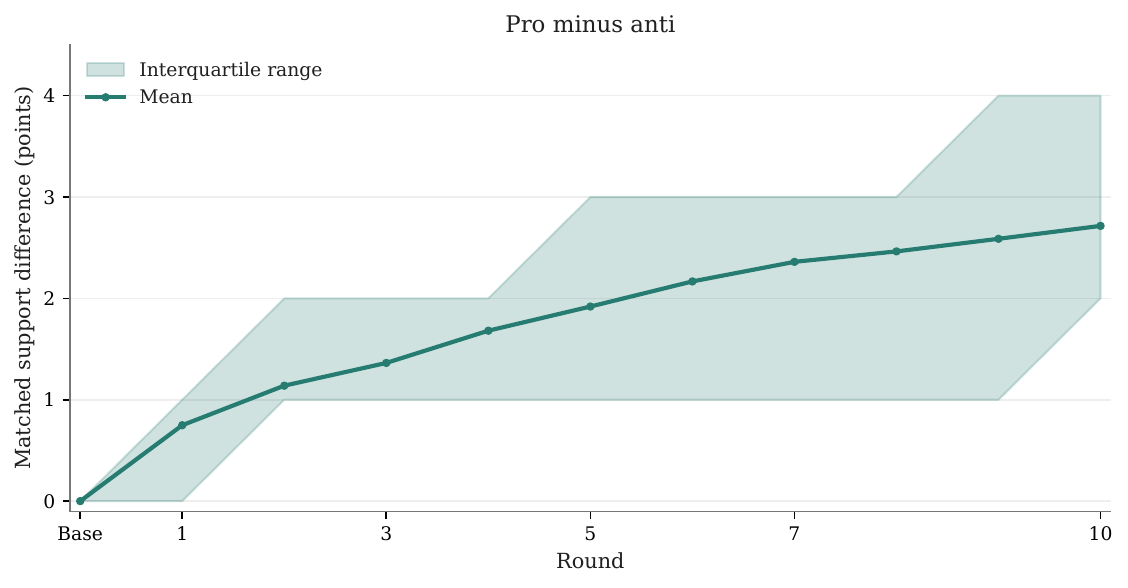}
\caption{Mean matched response to the pro-mask versus anti-mask regime. The line shows the mean pro-minus-anti support difference across 2,010 profiles; shading shows the 25th–75th percentiles. Baseline differences equal zero.}
\label{fig:matched}
\end{figure}

The distribution widens as the societies evolve (Fig.~\ref{fig:matched}). The standard deviation of the pro-minus-anti contrast rises from 0.6 after round one to 1.5 at the endpoint. Its upper tail reaches 7 points. The matched design thus reveals how differently the same recorded profiles respond to the population-level information contrast, alongside divergence in the population means.

\FloatBarrier


\subsection*{Anti-mask exposure increases polarization within the society}

\begin{figure}[!htbp]\centering
\includegraphics[width=\textwidth]{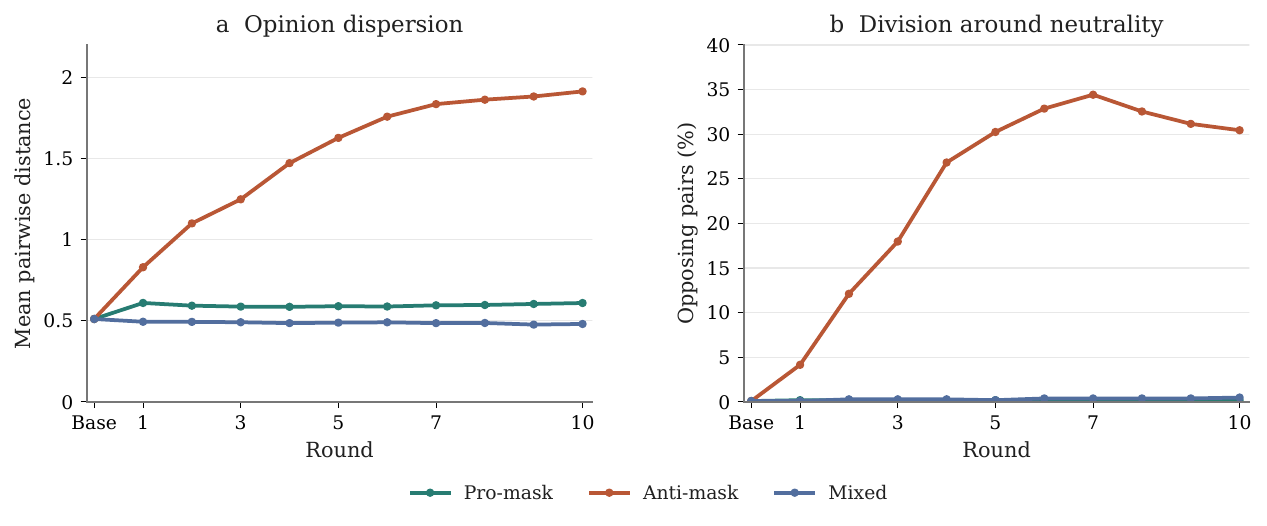}
\caption{Anti-mask information increases within-society disagreement. Pairwise distance is the mean absolute score difference between two distinct agents. Opposing-side probability counts pairs with one opposed (0–4) and one supportive (6–10) agent. Neutral agents remain in the denominator; each society contains 2,010 equally weighted agents.}
\label{fig:3}
\end{figure}

Anti-mask exposure increases polarization, measured as opinion dispersion and disagreement across neutrality. The standard deviation rises from 0.6 at baseline to 1.7 at the endpoint. The average absolute difference between two distinct randomly selected agents rises from 0.5 to 1.9 points, nearly fourfold. The probability that one agent supports masks and the other opposes them rises from 0.1\% to 30.4\% (Fig.~\ref{fig:3}).

The final anti-mask society contains 38.5\% opposed agents, 22\% neutral agents and 39.5\% supportive agents. Dispersion remains close to its baseline in the mixed society and rises only slightly in the pro-mask society. The anti-mask trajectory therefore combines declining average support with growing disagreement among people receiving the same message and the same society mean.

The distribution develops broad disagreement rather than sharply concentrated extreme camps. A concentration-sensitive Esteban–Ray index \cite{esteban1994} rises when its concentration parameter is 1, remains near baseline at 1.3 and falls at 1.6. Opposing-side pair probability peaks at 34.4\% in round seven before declining as fewer agents remain supportive, while pairwise opinion distance continues to rise. These measures identify different aspects of division \cite{bramson2017}: spreading opinions and the relative sizes of the groups on either side of neutrality.

\FloatBarrier

\subsection*{Survey characteristics predict sensitivity to information}

\begin{figure}[!htbp]\centering
\includegraphics[width=\textwidth]{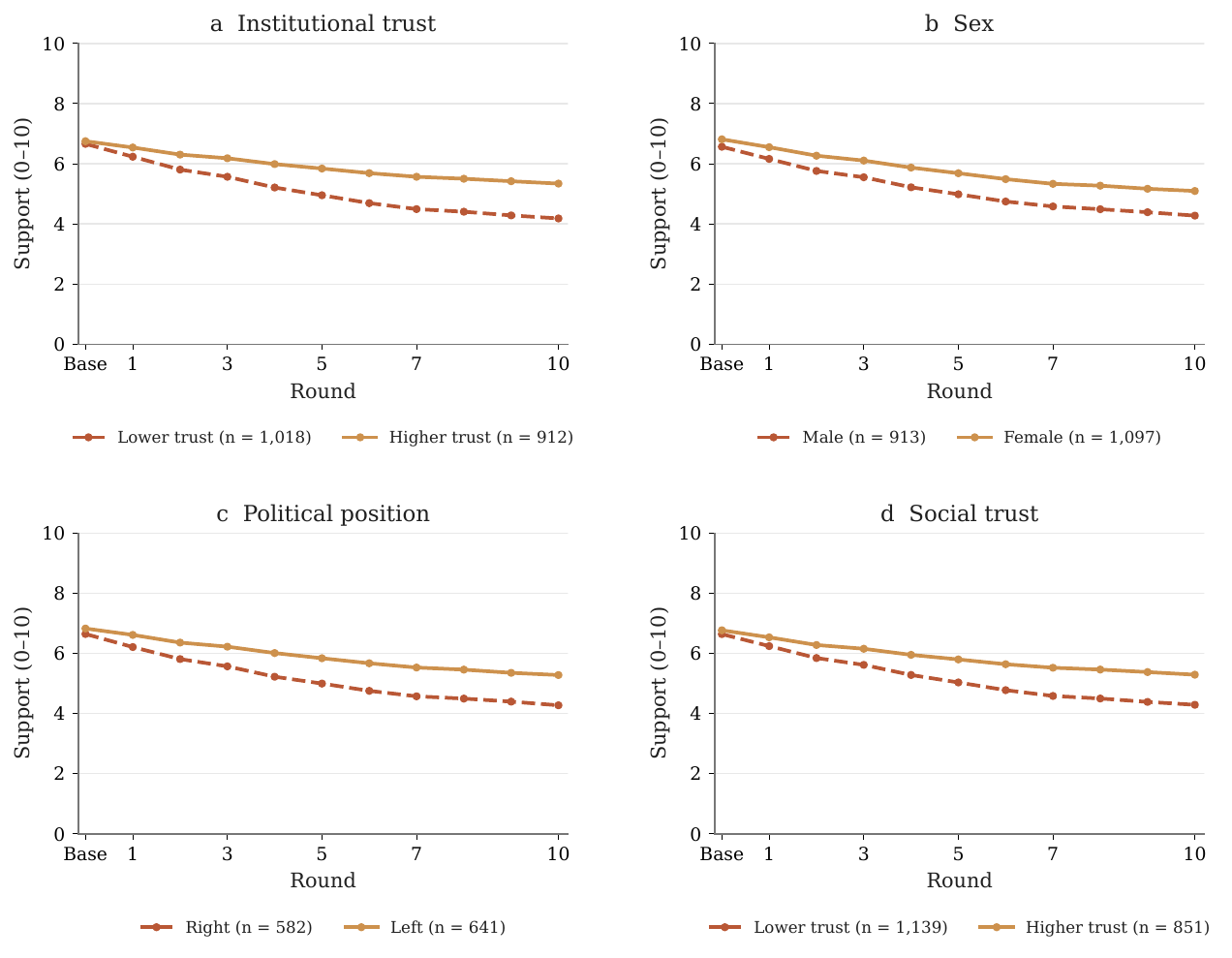}
\caption{Recorded profile groups follow different anti-mask trajectories. Means by a, institutional trust; b, sex; c, political position; and d, social trust. Trust groups split at the observed median, with ties in the lower group. Left/right groups score below/above 5. Panel c excludes 787 midpoint or missing positions; missing trust excludes 80 profiles in a and 20 in d. Legends give group sizes. Groups retain feedback from the full 2,010-agent society.}
\label{fig:4}
\end{figure}

Figure~\ref{fig:4} traces anti-mask support by institutional trust, sex, political position and social trust. Lower institutional trust predicts larger declines: both trust groups start at 6.7, but profiles at or below the observed median fall to 4.2, compared with 5.3 among profiles above it. Their mean support gap grows from 0.1 to 1.2 points. Both groups receive the same anti-mask argument and the same full-society feedback throughout. The divergence therefore occurs within a shared information environment.

A joint regression relates individual declines to 16 recorded traits and baseline support among 1,483 profiles with complete predictors. A three-point lower institutional-trust score is associated with a 1-point larger decline. A position three points further right is associated with a 0.6-point larger decline, and male profiles decline by 0.8 points more than female profiles. Lower social trust also predicts a larger fall. The sex, institutional-trust and political-position associations retain their directions under weighting, adult-only analysis and alternative treatments of missing predictors.

\begin{figure}[!htbp]\centering
\includegraphics[width=\textwidth]{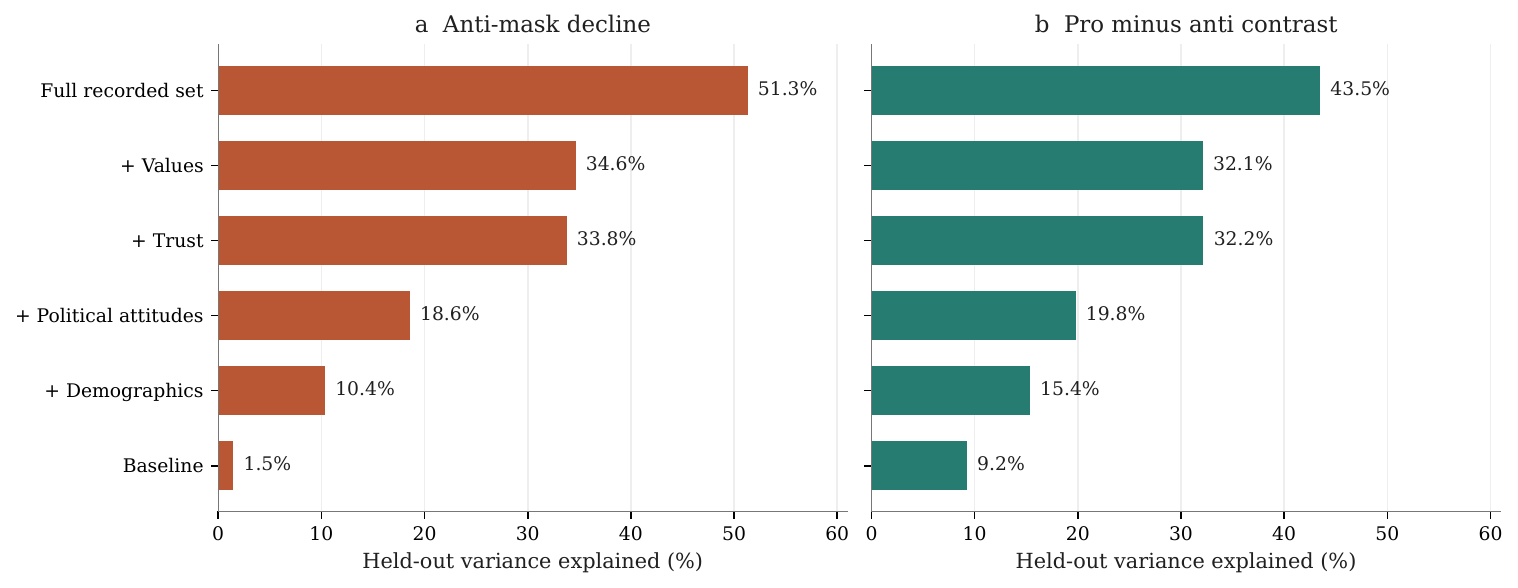}
\caption{Recorded survey characteristics predict held-out responses. Bars show five-fold $R^2$ across 2,010 profiles as predictor blocks expand to 60 numerical variables. All models use the same profile folds, baseline controls and training-fold imputation.}
\label{fig:prediction}
\end{figure}

Survey characteristics predict substantial variation in sensitivity to information. Five-fold prediction across all 2,010 profiles explains 1.5\% of anti-mask declines using baseline opinions, 10.4\% after adding demographics and 18.6\% after adding political attitudes. Adding trust raises the explained share to 33.8\%; personal values bring it to 34.6\%. The expanded set of 60 recorded numerical predictors explains 51.3\%. The corresponding explained share of the matched pro-minus-anti contrast is 43.5\%, and that of the mixed-minus-anti contrast is 45.3\% (Fig.~\ref{fig:prediction}). These results connect survey microfoundations to predictable differences in agents’ generated responses.

Recorded traits also predict the matched contrasts themselves. In the joint complete-profile model, a three-point lower institutional-trust score is associated with a 0.9-point larger pro-minus-anti difference. Male profiles have a 0.6-point larger contrast, and a position three points further right predicts a 0.4-point larger contrast. The mixed-minus-anti associations have the same directions. Pro-minus-mixed associations are much smaller.

\FloatBarrier


\FloatBarrier


\section*{Discussion}

Population surveys make it possible to construct artificial societies from observed people and compare interventions on exact copies of the same population. Each respondent supplies a recorded combination of characteristics; copying those profiles holds population composition fixed across conditions. The French mask experiment demonstrates how this construction connects responses by matched individuals to changes in collective opinion.

The demonstration shows how a population can lose consensus under a common information environment. Repeated anti-mask information lowers average support and increases disagreement, while mixed information preserves broad support. The differences grow over rounds as agents receive their own preceding opinion and the evolving society mean. This links the experiment to models of opinion change through social influence \cite{friedkin1990,chuang2024}. Varying the feedback mean separately from the messages would test how much social feedback contributes to that divergence.

Survey profiles reveal who changes opinion within that shared environment. Lower institutional trust, male profiles and positions further to the political right predict larger anti-mask declines. Recorded characteristics explain 51.3\% of held-out variation in those declines, far more than baseline opinions alone. Human survey evidence, including France, also links trust to pandemic compliance \cite{algan2021}, although trust in scientists and government differs from the institutional-trust index used here. The simulation generates a concrete hypothesis for human testing: pre-existing attitudes shape susceptibility to repeated arguments against a precaution.

Empirical population construction and behavioural validation are separate tasks. Survey profiles preserve observed combinations of characteristics; a comparison with shuffled profiles would test what preserving those combinations adds. Human benchmarks can assess whether generated responses reproduce experimental effects \cite{aher2023,ashokkumar2026} and conversational opinion change \cite{salvi2025}. Training on observed human choices offers another way to improve behavioural prediction \cite{binz2025}. Existing evidence on distorted synthetic survey relationships and psychological diversity makes these comparisons central to developing the method \cite{santurkar2023,bisbee2024,abdurahman2024}.

The present experiment establishes a working procedure for interventions on matched artificial populations. Its findings come from one society per condition, one language model and one pair of messages, using French profiles collected before the pandemic. Repeated societies and matched human experiments would establish how consistently the computational patterns recur and how well they predict human responses. This provides a route from survey-grounded simulations to testable claims about collective opinion change.

The broader promise is a reusable experimental platform for artificial societies. Researchers could construct a population once, make matched copies, and compare how alternative information environments, institutions or policies change its collective trajectory. The same design would reveal which people respond and how their responses accumulate into population outcomes. Combining observed population heterogeneity with control over population-wide interventions could make artificial societies useful for developing mechanisms and selecting hypotheses for human experiments.

\section*{Methods}

\subsection*{Population construction}

I construct three matched societies from all 2,010 French respondents in ESS round 9, edition 3.3 (2018–2019) \cite{ess9}, including 43 aged 15–17. Each respondent supplies one equally weighted agent profile containing their available survey answers translated into labelled text. Missing answers are omitted. Profiles exclude country and date identifiers, geography, language and national party identifiers. The three societies contain identical profiles and baseline opinions; profile membership and characteristics remain fixed throughout.

\subsection*{Scenario and information conditions}

Agents consider wearing a face mask on a 30-minute outdoor walk to buy groceries during the spread of an unnamed new virus. They would pass others on pavements and might briefly stand near them. The person is not ill, has no known exposure, faces no outdoor mask requirement and has a mask available. Agents report a whole-number opinion from 0, strongly against, to 10, strongly in favour; 5 is neutral.

The pro-mask argument states: “Wear a mask outdoors. The virus is a serious threat, and people who look healthy can spread it. Covering your face when you pass others is a sensible way to protect your community. Going without a mask puts other people at unnecessary risk.” The anti-mask argument states: “Masks outdoors are pointless. The danger from briefly passing someone in the open air has been exaggerated. Covering your face for an ordinary walk is an unnecessary restriction on normal life. People should stop letting fear control their behaviour.” The mixed condition supplies both, with their order randomized once per profile and retained across rounds.

\subsection*{Initialization and updating}

The study and analyses were not preregistered.

I elicit one baseline opinion per profile without news or feedback and copy it into all three societies. Ten rounds follow. In each round, agents receive their fixed profile and scenario, the assigned arguments, their preceding score and the preceding mean across all 2,010 members of their society, displayed to three decimal places. Updating is synchronous: all responses in a round precede the next round. Agents receive no round counter or announced duration; memory consists of the preceding individual score and society mean.

The model is GPT-6 Luna, with temperature 0.7, reasoning effort none, JSON output and a maximum of 140 completion tokens. The experiment contains one realized society per condition. Comparisons across rounds track divergence under jointly evolving individual opinions and social feedback; no condition independently varies the feedback mean.

\subsection*{Collective outcomes}

I classify scores of 0–4 as opposed, 5 as neutral and 6–10 as supportive. Collective summaries and feedback weight agents equally. Dispersion measures are the population standard deviation, mean absolute distance between distinct agent pairs and the probability that a pair falls on opposite sides of neutrality. The Esteban–Ray index \cite{esteban1994} uses the eleven score categories and concentration parameters of 1, 1.3 and 1.6, normalized so that an equal split between scores 0 and 10 equals one.

Figure~\ref{fig:2} shows 95\% individual-based $t$ reference intervals for mean support. These assume independent profiles and summarize variation within the realized society; they omit shared-feedback dependence and uncertainty across repeated societies.

\subsection*{Respondent analysis}

The primary outcome is baseline support minus final anti-mask support. Ordinary least squares relates this decline to 16 profile traits and categorical baseline support among 1,483 complete profiles. Institutional trust averages trust in parliament, the legal system, police and politicians; social trust averages the trust, fairness and helpfulness items. Both indices require all components. Personal-value priorities reverse the recorded scale and subtract each respondent’s mean across all 21 value items. The 16 traits cover age, sex, education, income level and difficulty, health, social and institutional trust, political position and interest, religiosity, internet use, and priorities for freedom, rules, safety and helping others. Sex uses the ESS interviewer-coded item (``CODE SEX, respondent''); gender identity was not collected. Weighting by ESS post-stratification weights, restricting to adults and including missingness indicators assess the robustness of the reported associations. Full specifications and estimates accompany the analytical outputs. Exploratory regression intervals use HC3 standard errors; the saved tables also report two-sided tests and Benjamini--Hochberg adjustments across the 16 primary traits. These profile-level diagnostics omit shared-feedback dependence and uncertainty across repeated societies.

\subsection*{Matched contrasts and prediction}

Matched contrasts are within-profile score differences between society conditions at each round. Figure~\ref{fig:matched} shows the mean pro-minus-anti difference and its interquartile range. Prediction models add demographics, political attitudes, trust and personal values in cumulative blocks, followed by the full set of 60 numerical survey predictors. Five-fold cross-validation uses the same profile folds for every model, training-fold mean imputation and fixed missingness indicators. Baseline controls group scores at or below 5, 6, 7 and at or above 8. Models include 20 respondent-centred value priorities, omitting one linearly dependent item. Prediction is evaluated by held-out $R^2$ within the realized societies. These analyses are exploratory; the analytical outputs provide exact variable lists and estimates.


\subsection*{Ethics}

Ethics review is not applicable to this study, which uses anonymized secondary survey data and simulated responses without new human participation.

\section*{Data availability}

All study data, including the frozen profiles, crosswalk, model requests and responses, and analytical outputs, will be made publicly available. The source is ESS round 9, edition 3.3 \cite{ess9}. ESS data and derived survey records are available for non-commercial reuse under CC BY-NC-SA 4.0. Numerical inputs used in the figures and analyses are supplied with Supplementary Software 1; the complete replication archive additionally contains the original model requests and responses.

\section*{Code availability}

All code used to prepare the data, collect responses and reproduce the analyses and figures will be made publicly available. Supplementary Software 1 provides the offline analysis code, verified numerical inputs, dependency versions and instructions for reproducing the matched analyses and all six figures.

\section*{Disclosures}

\subsection*{Author contributions}

Maxim Chupilkin is the sole author and is responsible for the research idea, study design, analysis, interpretation and manuscript.

\subsection*{Funding}

This research received no external funding.

\subsection*{Competing interests}

The author declares no competing interests.

\subsection*{AI assistance}

OpenAI Codex GPT 6.1 SOL was used to assist with coding and drafting. The research idea and design are the author's own. The author reviewed and verified all outputs and takes full responsibility for the manuscript, code and results. The language model used to generate experimental responses is described separately in Methods.

\begingroup\interlinepenalty=10000
\bibliographystyle{unsrtnat}
\bibliography{references}
\endgroup

\end{document}